\documentclass[aps,prb,twocolumn,superscriptaddress,amsmath,amssymb,floatfix]{revtex4-2}
\usepackage[T1]{fontenc}
\usepackage[utf8]{inputenc}
\usepackage{graphicx}
\usepackage{bm}
\usepackage{newunicodechar}
\newunicodechar{μ}{\ensuremath{\mu}}
\usepackage[colorlinks=true,linkcolor=blue,citecolor=blue,urlcolor=blue]{hyperref}

\begin{document}
\title{Local pressure, anharmonicity, and pair-distribution asymmetry in bcc niobium from X-ray absorption spectroscopy}
\author{J.~E.~F.~S.~Rodrigues}
\email{rodrigues.joaoelias@esrf.fr}
\affiliation{European Synchrotron Radiation Facility (ESRF), 71 Avenue des Martyrs, 38000 Grenoble, France}
\author{E.~Mijit}
\affiliation{Institut de Min\'eralogie, de Physique des Mat\'eriaux et de Cosmochimie (IMPMC), Paris, France}
\author{T.~Irifune}
\affiliation{Experimental Earth Science, Geodynamics Research Center, Ehime University, Johoku, Matsuyama 790-0826, Ehime, Japan}
\author{M.~M.~Ferrer}
\affiliation{European Synchrotron Radiation Facility (ESRF), 71 Avenue des Martyrs, 38000 Grenoble, France}
\affiliation{CCAF, PPGCEM/CDTec, Federal University of Pelotas, 96010-610, Pelotas, Rio Grande do Sul, Brazil}
\date{\today}
\begin{abstract}
Nb $K$-edge X-ray absorption spectroscopy of Nb foils cooled to 10 K and compressed to 50.7 GPa in diamond anvil cells is used to establish a complete local-structure workflow for elemental bcc metals. A two-shell model with a common lattice parameter reproduces all EXAFS spectra. Between 10 and 295 K, both the $\langle 111\rangle$ and $\langle 100\rangle$ shells follow a correlated Debye model with $\theta_{D} = 295(1)$ K. Third cumulants give a cubic anharmonicity $k_{3}/k_{0} = 0.29(14)$ Å$^{-1}$ and recover a thermal expansion of $1.02(14)\times 10^{-5}$ K$^{-1}$ that Gaussian fits miss; a model-free Monte Carlo inversion of the first-shell pair distribution confirms this asymmetry. With the 0 GPa spectrum of the same foil as volume reference and a literature equation of state (EOS), the EXAFS volumes give the pressure inside the foil, which exceeds the gold-marker pressure by up to 4.2 GPa at 50.7 GPa. The second-shell Debye–Waller factor stiffens with a local Grüneisen parameter $\gamma_{2} = 2.11(14)$; the first shell gives $\gamma_{1} = 1.53(13)$ below 30 GPa and then develops excess disorder and an asymmetry that grows under compression, opposite to the quasi-harmonic expectation. FDMNES calculations at five pressures reproduce the XANES to within $0.4$–$0.6\%$ and the $a^{-2}$ scaling of the multiple-scattering resonances, and trace the growth of the edge shoulder to Nb $5p$ states moving toward the Fermi level. The first-shell signatures are discussed as deviatoric-stress disorder or as a precursor of the $C_{44}$ softening predicted for group-V metals; Nb is proposed as a reference case for V, Ta, Cr, Mo, and W.
\end{abstract}
\maketitle
\section{Introduction}\label{sec:introduction}

The elemental bcc transition metals of groups V and VI (V, Nb, Ta, Cr, Mo, W) are the textbook case of a simple structure with complex lattice dynamics. Their phonon spectra carry anomalies linked to Fermi-surface nesting, their equations of state (EOS) serve as pressure scales and shock standards, and their responses to compression differ in ways that are not obvious from the shared structure. Vanadium leaves the bcc structure for a rhombohedral phase at 69 GPa~\cite{Ding2007}, which first-principles work ties to a mechanical instability of the trigonal shear constant $C_{44}$~\cite{Koci2008,Landa2006}. Tantalum, in contrast, exhibits a nearly constant superconducting $T_{c}$ to 45 GPa~\cite{Struzhkin1997} and is generally treated as a ``well-behaved'' bcc reference.

Niobium sits between these two extremes and is, therefore, an ideal case study. It has the highest $T_{c}$ of the elements. Anomalies in $T_{c}$ at 5--6 GPa and 60--70 GPa have been attributed to electronic topological transitions~\cite{Struzhkin1997}, an anomalous softening of the acoustic velocities appears near 4.8 GPa~\cite{Zou2018}, calculations predict a softening of $C_{44}$ near 50 GPa~\cite{Landa2006}, and an orthorhombic distortion was reported at high pressure and temperature~\cite{Errandonea2020}. At room temperature, Nb nevertheless stays bcc over the whole range explored here, and its EOS is well constrained by shock, ultrasonic, and diffraction data~\cite{McQueen1970,Katahara1976,Takemura2006,Zou2018}. Experimentally, Nb is convenient: $^{93}$Nb is the only stable isotope, and the \emph{K} edge at 18.99 keV passes through diamond anvils with good transmission and gives EXAFS to high wavenumber.

Diffraction measures the average lattice, while EXAFS measures the distribution of distances between an absorber and its neighbors, shell by shell, through the cumulants of the pair distribution $P(r)$: the mean distance $C_{1}$, the mean-square relative displacement $\sigma^{2} = C_{2}$, and the asymmetry $C_{3}$~\cite{Fornasini2015}. These quantities give access to local force constants, to the anharmonicity of the effective pair potential, and to the difference between the bond expansion and the lattice expansion~\cite{Frenkel1993}. Under pressure, they also give the lattice parameter of the sample itself, which with a known EOS turns the sample into its own pressure gauge. The XANES region adds the response of the unoccupied electronic states and of the multiple-scattering resonances to the same compression.

Two practical difficulties limit such studies for bcc metals. First, the eight $\langle 111\rangle$ first neighbors and the six $\langle 100\rangle$ second neighbors differ in distance by only 13\% and overlap strongly in $R$ space, so neither shell can be isolated by Fourier filtering. Second, the asymmetry of $P(r)$ is correlated with its centroid in cumulant fits, so thermal expansion and $C_{3}$ are rarely determined independently. In this paper, we address both with three independent Nb $K$-edge data sets: a cryostat series from 10 to 295 K, and two diamond anvil cell (DAC) series to 38.7 and 50.7 GPa. We combine FEFF fits with a common lattice parameter, a cumulant ratio analysis after subtracting the second shell calculated with FEFF, and a model-free Monte Carlo (MC) inversion of the first-shell $P(r)$ as an independent check of its asymmetry, and we compare the XANES with FDMNES calculations at five pressures. We derive Debye and Einstein temperatures, the cubic anharmonicity of the first-neighbor bond, shell-resolved local Grüneisen parameters, and the pressure inside the foil. We then discuss which features are generic for bcc metals and which are specific to Nb.

\section{Methods}\label{sec:methods}

\subsection{Experiments}\label{sec:experiments}

The three experiments (runs) were carried out independently. Each run is therefore calibrated only on its own reference foil and analyzed with its own energy shift $\Delta E_{0}$. \emph{Run1}: a 17 μm thick Nb foil laser-cut to a 15 μm disc was loaded in a DAC with 150 μm culets and nano-polycrystalline diamond (NPD) anvils, with Ne as pressure medium; ruby pressures were 10.4, 19.97, 28.53 and 38.66 GPa. \emph{Run2}: the same type of foil was loaded between $200 \times 300$ μm NPD culets with Ne. Fifteen pressure points from 13.6 to 50.7 GPa (gold scale) were measured with two scans each, followed by 118 consecutive scans at the last point. A 0 GPa scan of the foil inside the cell serves as volume reference, and Nb diffraction pressures were recorded for comparison. \emph{Run3}: a Nb foil was cooled in a liquid-He cryostat between 10 and 270 K; a room-temperature reference foil measured downstream in every scan provides a 295 K point on the same energy scale. All spectra were recorded in transmission. Further details and the data-reduction parameters are given in the Supplemental Material (Sec.~S1).

\subsection{EXAFS modeling}\label{sec:exafs-modeling}

Spectra were normalized and background-subtracted with \emph{Larch}~\cite{Newville2013}. The EXAFS of a single-scattering path $j$ was modeled with the cumulant expansion:

\begin{multline}
\chi_{j}(k) = \frac{N_{j}S_{0}^{2}\left| f_{j}(k) \right|}{kR_{j}^{2}}\\ \times e^{- 2k^{2}\sigma_{j}^{2} - 2R_{j}/\lambda(k)}\sin\left\lbrack 2kR_{j} - \frac{4}{3}C_{3,j}k^{3} + \phi_{j}(k) \right\rbrack,\label{eq:1}
\end{multline}

with the effective amplitude $\left| f_{j} \right|$, phase $\phi_{j}$ and mean free path $\lambda$ calculated with \emph{FEFF8L}~\cite{Rehr2000,Ankudinov1998}. In bcc, $R_{1} = \frac{\sqrt{3}}{2}a$ ($N_{1} = 8$) and $R_{2} = a$ ($N_{2} = 6$); both shells were fitted with one lattice parameter $a$ and independent $\sigma_{1}^{2}$, $\sigma_{2}^{2}$ (\emph{two-shell model}, $R = 1.7$--3.4 Å). The \emph{eight-path model} adds the third and fifth shells and the triangular multiple-scattering paths ($R = 1.7$--5.3 Å) and refines $C_{3}$ of shells 1 and 2. FEFF was recomputed at the lattice parameter of every pressure point. Fit ranges, the path list, model tests and the fourth cumulant are given in Secs.~S2--S3 of the Supplemental Material.

\subsection{Ratio method}\label{sec:ratio-method}

After subtracting the FEFF signal of all paths except the first shell, the first shell was back-transformed and compared with a reference (10 K, 13.6 GPa, or 10.4 GPa) through:

\begin{equation}
\begin{aligned}
&\ln\frac{A(k)}{A_{ref}(k)} \simeq c_{0} - 2k^{2}\Delta\sigma^{2},\\
&\phi(k) - \phi_{ref}(k) \simeq 2k\Delta R - \frac{4}{3}k^{3}\Delta C_{3},
\end{aligned}\label{eq:2}
\end{equation}

following Bunker~\cite{Bunker1983}. The full expressions including $\Delta C_{4}$ are given in Sec.~S4.

\subsection{Monte Carlo inversion of the first-shell distribution}\label{sec:monte-carlo-inversion-of-the-first-shell-distribution}

To test the asymmetry without assuming a cumulant expansion, the first-shell $P(r)$ was represented by a histogram of weights $p_{i} \geq 0$ ($\sum_{i}^{}p_{i} = 1$) on a 0.01 Å grid spanning $R_{1} \pm 0.25$ Å. The first-shell signal is therefore

\begin{equation}
\chi_{1}(k) = \sum_{i}^{}p_{i}\,\chi_{1}^{(0)}\left( k;r_{i} \right),\label{eq:3}
\end{equation}

where $\chi_{1}^{(0)}\left( k;r_{i} \right)$ is the FEFF first-shell signal for a sharp distance $r_{i}$ [Eq.~(\ref{eq:1}) with $\sigma^{2} = C_{3} = 0$], including the $r^{- 2}e^{- 2r/\lambda}$ factor and the same $S_{0}^{2}$ and $\Delta E_{0}$ as the fits. The weights were sampled by Metropolis MC~\cite{McGreevy1988,Timoshenko2012} with the cost function:

\begin{equation}
\Phi = \frac{1}{2\varepsilon^{2}}|{\widetilde{\chi}}_{d} - {\widetilde{\chi}}_{1}|^{2} + \frac{\Lambda}{2}\sum_{i}^{}(p_{i + 1} - 2p_{i} + p_{i - 1})^{2},\label{eq:4}
\end{equation}

where $\widetilde{\chi}$ is the complex Fourier transform over $R = 1.7$--3.4 Å, ${\widetilde{\chi}}_{d}$ is the data after subtraction of all other paths, and the second term penalizes roughness. The noise level $\varepsilon$ was scaled so that $\chi^{2}/\nu = 1$; after annealing, four chains were sampled and the cumulants $C_{1}$--$C_{3}$ were computed from every sampled $P(r)$. The bias of the inversion was determined on noiseless FEFF spectra with $C_{3} = 0$ at the same $\sigma^{2}$ and $k$ range and subtracted; tests on synthetic spectra with known $C_{3}$ are given in Sec.~S5.

\subsection{Lattice dynamics}\label{sec:lattice-dynamics}

The temperature dependence of $\sigma^{2}$ was described by the correlated Debye model (Sec.~S3)~\cite{Sevillano1979} and by the Einstein model,

\begin{equation}
\sigma_{E}^{2}(T) = \sigma_{st}^{2} + \frac{\hslash^{2}}{2\mu k_{B}\theta_{E}}\coth\frac{\theta_{E}}{2T},\label{eq:5}
\end{equation}

with $\mu$ the Nb--Nb reduced mass and $\sigma_{st}^{2}$ a static term. For an effective pair potential $V(r) = \frac{1}{2}k_{0}r^{2} - k_{3}r^{3}$, the classical limit gives~\cite{Frenkel1993}:

\begin{equation}
C_{3} = 6\frac{k_{3}}{k_{0}}\sigma^{4},\quad\quad\Delta R_{th} = 3\frac{k_{3}}{k_{0}}\sigma^{2},\quad\quad k_{0} = \mu(\frac{k_{B}\theta_{E}}{\hslash})^{2}.\label{eq:6}
\end{equation}

Under pressure, $\theta_{E}$ at 295 K follows from Eq.~(\ref{eq:5}) with the static term of the cryostat series, and the local Grüneisen parameter of shell $j$ is defined as

\begin{equation}
\gamma_{j} = - \frac{d\ln\theta_{E,j}}{d\ln V}.\label{eq:7}
\end{equation}

\subsection{Local pressure}\label{sec:local-pressure}

The pressure inside the foil follows from its EXAFS volume $(\frac{V}{V_{0}}) = \left( \frac{a}{a_{0}} \right)^{3}$ and the third-order Birch--Murnaghan EOS,

\begin{equation}
\begin{aligned}
&P = \frac{3B_{0}}{2}\left( f^{7/2} - f^{5/2} \right)\left\lbrack 1 + \frac{3}{4}\left( B_{0}^{'} - 4 \right)(f - 1) \right\rbrack,\\
&f = \left(\frac{V_{0}}{V}\right)^{2/3},
\end{aligned}\label{eq:8}
\end{equation}

with $B_{0} = 170.5$ GPa and $B_{0}^{'} = 3.85$, the average of four literature sets~\cite{McQueen1970,Katahara1976,Takemura2006,Zou2018}. The volume reference $a_{0} = 3.2911(51)$ Å is the EXAFS lattice parameter of the Run2 foil at 0 GPa in the same cell, fitted with its own $\Delta E_{0}$ and the same model. The effect of other $a_{0}$ choices is given in Sec.~S7.

\subsection{XANES calculations}\label{sec:xanes-calculations}

Nb $K$-edge XANES were calculated with \emph{FDMNES}~\cite{Joly2001,Bunau2009} for bcc Nb (space group $Im\bar{3}m$) at the five pressures 0, 13.6, 27.3, 37.8, and 50.7 GPa. The lattice parameters were the crystallographic value $a_{0} = 3.3004$ Å scaled by the EXAFS compression measured in the same cell, $a = 3.3004\, a_{EXAFS}/3.2911$ Å (3.3004, 3.2423, 3.1620, 3.1226 and 3.0736 Å). Each pressure was computed in two ways: with the multiple-scattering (Green function, muffin-tin) approach in a 7 Å cluster (65 atoms) and with the finite-difference method (FDM) beyond the muffin-tin approximation in a 6 Å cluster (59 atoms). Both used self-consistent potentials, included electric quadrupole transitions, and were convolved with the default core-hole and final-state broadening; the \emph{p}-projected density of states of the absorber was written for every case. Measured and calculated spectra were treated identically: energies were referred to the first inflection point $E_{d1}$ of each spectrum, and the absorption was normalized to zero at $E_{d1} - 12$ eV and to unity over $E_{d1} + 50$--100 eV. The positions of the resonances A, B and C (maxima in $E_{d1} + 10$--25, 33--55 and 68--105 eV) and the shoulder intensity at $E_{d1} + 2.25$ eV were extracted with the same procedure for both. The input files and convergence details are given in Sec.~S8.

\section{Results}\label{sec:results}

\subsection{Data and fits}\label{sec:data-and-fits}

The full data sets are mapped in Fig. S1 of the Supplemental Material~\cite{SM}, and Fig. 1(c) exhibits the Run2 $\left| \chi(R) \right|$ as a function of pressure. With temperature, the oscillations damp uniformly up to $k = 18$ Å$^{- 1}$; with pressure, they stretch to higher $k$, and the $\left| \chi(R) \right|$ doublet moves to shorter distance and sharpens. The two-shell model reproduces all spectra [Fig. 1(a,b)] with R-factors of 0.007--0.012. A global fit of the cryostat series gives $S_{0}^{2} = 0.985(15)$ and $\Delta E_{0} = 4.87(16)$ eV; Run1 alone gives $S_{0}^{2} = 1.000(29)$, and Run2 uses the cryostat value. The 295 K reference-foil point gives $\sigma_{1}^{2} = 0.00720(33)$ and $\sigma_{2}^{2} = 0.00799(74)$ Å$^{2}$. The foil inside the DAC at 0 GPa gives $\sigma_{1}^{2} = 0.00735(27)$ and $\sigma_{2}^{2} = 0.00802(62)$ Å$^{2}$, identical within error, so the two foils have the same static disorder and the loading itself adds none.

\begin{figure*}
\centering
\includegraphics[width=0.92\textwidth]{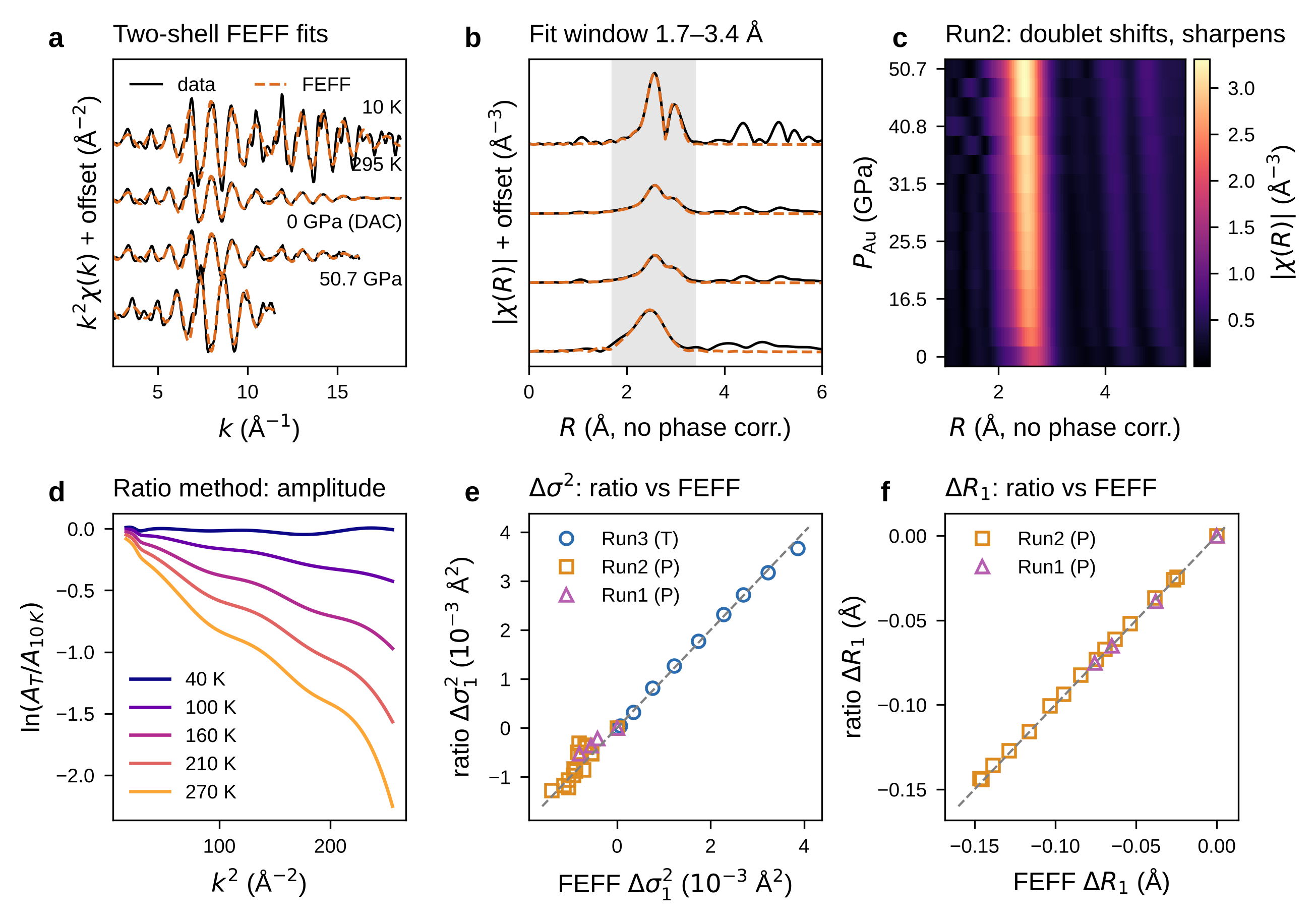}
\caption{\emph{EXAFS fits and ratio analysis.} (a) $k^{2}\chi(k)$ and (b) $\left| \chi(R) \right|$ (black) with two-shell FEFF fits (dashed) for 10 K, 295 K, 0 GPa (DAC) and 50.7 GPa; grey band: fit range. (c) $\left| \chi(R) \right|$ of Run2 against gold pressure, 0--50.7 GPa ($k = 3$--11 Å$^{- 1}$). (d) First-shell amplitude ratios relative to 10 K against $k^{2}$, after subtraction of the second shell. (e) Ratio-method against FEFF $\Delta\sigma_{1}^{2}$ and (f) $\Delta R_{1}$; dashed lines: 1:1. The corresponding phase differences are shown in Fig. S4.}
\label{fig:1}
\end{figure*}

\subsection{Ratio method against FEFF}\label{sec:ratio-method-against-feff}

Once the second shell is subtracted, the cumulant ratio analysis agrees with FEFF [Fig. 1(d--f)]. $\Delta\sigma_{1}^{2}$ from the quadratic amplitude fit differs by at most $2 \times 10^{- 4}$ Å$^{2}$ (0.00367 against 0.00387 Å$^{2}$ at 270 K), $\Delta C_{4}$ is zero within $3 \times 10^{- 6}$ Å$^{4}$, and the linear phase gives $\Delta R_{1}$ within $- 0.001$ to $+ 0.003$ Å of FEFF over the full compression of 0.15 Å. Without the subtraction, a first-shell window underestimates $\Delta\sigma_{1}^{2}$ by about 25\% [Fig. S2(c)]. The ratio phase (Fig. S4), however, cannot resolve the 0.001--0.006 Å thermal shifts: residuals of the second shell and the $\Delta R$--$\Delta C_{3}$ correlation dominate there, and the ratio $\Delta C_{3}$ is slightly negative ($- 6 \times 10^{- 5}$ Å$^{3}$ at 270 K) where FEFF finds it positive. This disagreement is the main motivation for the independent MC inversion below.

\subsection{Temperature dependence and anharmonicity}\label{sec:temperature-dependence-and-anharmonicity}

Between 10 and 295 K, $\sigma_{1}^{2}$ rises from 0.00269 to 0.00720 Å$^{2}$ and $\sigma_{2}^{2}$ from 0.00291 to 0.00799 Å$^{2}$ [Fig. 2(a)]. The correlated Debye model gives $\theta_{D} = 294.7(1.2)$ K and 295.6(1.1) K for the two shells, with static terms of only $4.9 \times 10^{- 4}$ and $4.7 \times 10^{- 4}$ Å$^{2}$. The Einstein temperatures are 217.1(1.4) and 205.7(1.2) K. The first-shell value corresponds to an effective bond-stretching force constant $k_{0} = 3.89$ eV Å$^{- 2}$ (62.3 N m$^{- 1}$). Within the correlated Debye model, the two shells are equally stiff: the $\langle 111\rangle$ and $\langle 100\rangle$ pairs share the same Debye temperature, even though their distances differ by 13\%.

Gaussian fits demonstrate almost no thermal expansion [Fig. 2(b)]: the two-shell model gives $\alpha = 4.3(8) \times 10^{- 6}$ K$^{- 1}$, and the eight-path model without $C_{3}$ gives none. With third cumulants, the eight-path model ($S_{0}^{2} = 0.950(19)$, R = 0.033) yields $a$ increasing from 3.2973 to 3.3042 Å and $\alpha = 1.02(14) \times 10^{- 5}$ K$^{- 1}$ between 100 and 295 K. $C_{3}$ is positive and grows with temperature for both shells [Fig. 2(c)]; at 295 K, $C_{3}^{(1)} = 1.1(1.1) \times 10^{- 4}$ and $C_{3}^{(2)} = 3.1(1.8) \times 10^{- 4}$ Å$^{3}$. A weighted fit of $C_{3}^{(1)}$ against $\sigma_{1}^{4}$ above 100 K [Fig. 2(d)] gives $k_{3}/k_{0} = 0.29(14)$ Å$^{- 1}$ ($k_{3} = 1.14$ eV Å$^{- 3}$). Through Eq.~(\ref{eq:6}), this result predicts a first-shell thermal shift of 0.0040(19) Å between 10 and 295 K, against 0.0059 Å measured. The expansion and the third cumulant are, then, mutually consistent, but individual $C_{3}$ values lie only 1--1.5 standard deviations from zero.

\begin{figure*}
\centering
\includegraphics[width=0.92\textwidth]{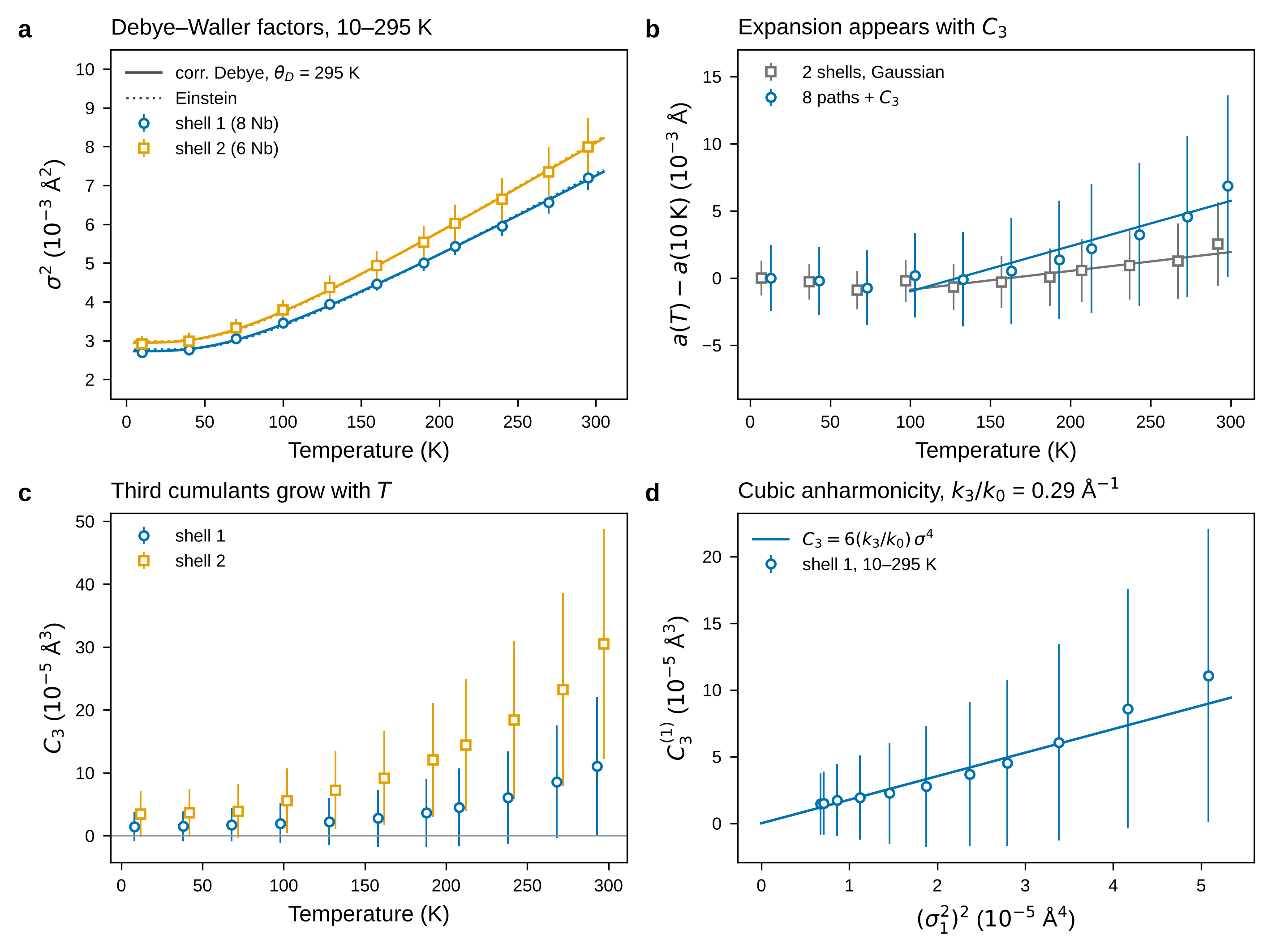}
\caption{\emph{Temperature dependence (Run3).} (a) $\sigma^{2}$ of shells 1 and 2 with correlated Debye (solid) and Einstein (dotted) fits. (b) Lattice-parameter change from 10 K for the Gaussian two-shell model and for the eight-path model with $C_{3}$; lines: linear fits 100--295 K. (c) Third cumulants of shells 1 and 2. (d) $C_{3}^{(1)}$ against $\sigma_{1}^{4}$ with the fit of Eq.~(\ref{eq:6}).}
\label{fig:2}
\end{figure*}

\subsection{Model-free first-shell distribution}\label{sec:model-free-first-shell-distribution}

Fig. 3 displays the first-shell $P(r)$ recovered by the MC inversion. For the temperature series ($k = 3$--17 Å$^{- 1}$), the model reproduces the shell-2-subtracted data over the full first-shell region (Fig. S5), and the width of the recovered distribution agrees with the Gaussian fits: $C_{2}$ differs from $\sigma_{1}^{2}$ by at most $3 \times 10^{- 4}$ Å$^{2}$ up to 240 K and by $6 \times 10^{- 4}$ Å$^{2}$ at 295 K. On synthetic FEFF spectra with realistic asymmetry ($C_{3}/\sigma^{3} \leq 0.3$), the inversion recovers 90--97\% of the input $C_{3}$ for $k = 3$--17 Å$^{- 1}$ and 67--88\% for $k = 3$--11 Å$^{- 1}$ (Sec.~S5).

\begin{figure*}
\centering
\includegraphics[width=0.92\textwidth]{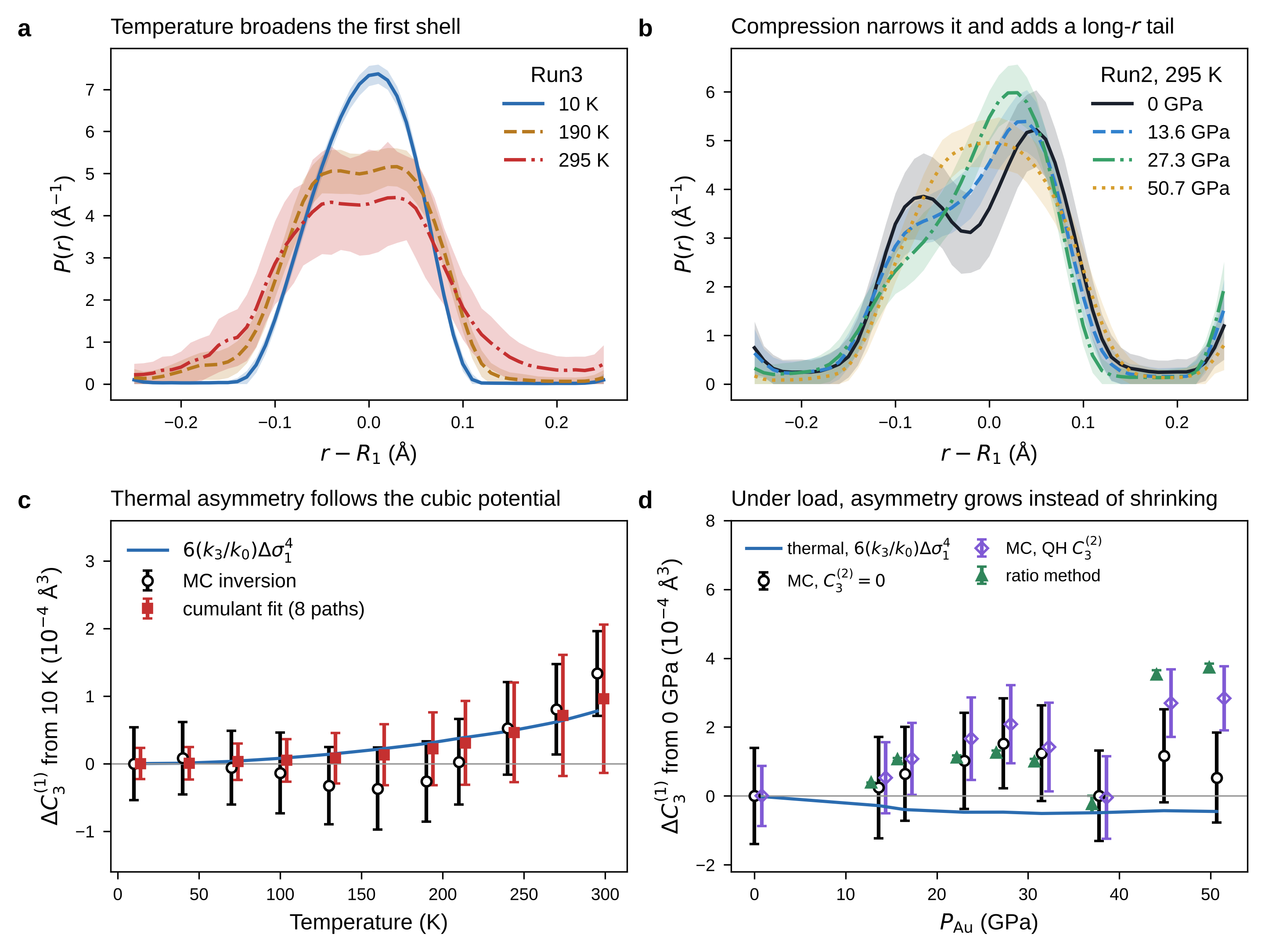}
\caption{\emph{Model-free first-shell pair distribution from the MC inversion [Eqs.~(\ref{eq:3}) and (\ref{eq:4})].} (a) $P(r)$ of Run3 at 10, 190, and 295 K and (b) of Run2 at 0, 13.6, 27.3, and 50.7 GPa (295 K), plotted against $r - R_{1}$ with $R_{1}$ from the FEFF fits; bands: 16--84\% range of the sampled distributions. In (b) the resolution is limited to $\approx 0.2$ Å by $k \leq 11$ Å$^{- 1}$. (c) Change of the first-shell third cumulant from 10 K: MC inversion, eight-path cumulant fit, and $6\left( k_{3}/k_{0} \right)\Delta\sigma_{1}^{4}$ with $k_{3}/k_{0} = 0.29$ Å$^{- 1}$. (d) Change of $C_{3}^{(1)}$ from 0 GPa for two assumptions on the second-shell asymmetry ($C_{3}^{(2)} = 0$; quasi-harmonic scaling from 295 K, QH), ratio-method $\Delta C_{3}$ (relative to 13.6 GPa, shifted to the MC mean there), and the thermal expectation from the measured $\sigma_{1}^{2}$.}
\label{fig:3}
\end{figure*}

Relative to 10 K, $\Delta C_{3}$ stays within $\pm 0.4 \times 10^{- 4}$ Å$^{3}$ of zero up to 210 K and rises to $0.8(7) \times 10^{- 4}$ Å$^{3}$ at 270 K and $1.3(6) \times 10^{- 4}$ Å$^{3}$ at 295 K [Fig. 3(c)]. The cumulant fit gives 0.7 and $1.0 \times 10^{- 4}$ Å$^{3}$, and Eq.~(\ref{eq:6}) with $k_{3}/k_{0} = 0.29$ Å$^{- 1}$ gives 0.6 and $0.8 \times 10^{- 4}$ Å$^{3}$. Between 130 and 190 K, the MC values lie 0.3--0.5$\times 10^{- 4}$ Å$^{3}$ below the fit, within one standard deviation. The centroid of $P(r)$ moves by 0.0035 Å between 10 and 295 K, close to the 0.0040(19) Å predicted by Eq.~(\ref{eq:6}). The model-free distribution, therefore, corroborates the sign, size, and temperature dependence of the thermal asymmetry, and with it the thermal expansion that Gaussian fits miss.

Under pressure ($k = 3$--11 Å$^{- 1}$), the inversion is less constrained. The double-peak structure of $P(r)$ at 0 GPa [Fig. 3(b)] is at the resolution limit $\pi/(2\Delta k) \approx 0.2$ Å and should not be read as structure. The absolute first-shell $C_{3}$ also depends on the asymmetry assumed for the subtracted second shell. We bracket it with two choices: $C_{3}^{(2)} = 0$, and the 295 K value scaled quasi-harmonically as $\left( \sigma_{2}^{2} \right)^{2}$. They differ by up to $2.2 \times 10^{- 4}$ Å$^{3}$ at 0 GPa and by less than $0.4 \times 10^{- 4}$ Å$^{3}$ above 40 GPa (Fig. S5). The \emph{change} with compression, however, has the same sign for both [Fig. 3(d)]. Averaged over the six points between 23.0 and 50.7 GPa, $C_{3}^{(1)}$ exceeds its 0 GPa value by $0.9 \times 10^{- 4}$ Å$^{3}$ ($C_{3}^{(2)} = 0$) or $1.8 \times 10^{- 4}$ Å$^{3}$ (quasi-harmonic $C_{3}^{(2)}$). The thermal relation $C_{3} = 6\left( k_{3}/k_{0} \right)\sigma_{1}^{4}$ predicts a decrease of $0.5 \times 10^{- 4}$ Å$^{3}$, because $\sigma_{1}^{2}$ falls. The excess over the thermal expectation is, therefore, $1.4(1.1)$ to $2.2(7) \times 10^{- 4}$ Å$^{3}$. The ratio method gives positive $\Delta C_{3}$ relative to 13.6 GPa at all selected points except 37.8 GPa, up to $3.3 \times 10^{- 4}$ Å$^{3}$ at 50.7 GPa. The MC inversion also presents a minimum at 37.8 GPa, the point with the lowest noise. At the same time, the MC width exceeds the Gaussian $\sigma_{1}^{2}$ by $(1.5$--$1.9) \times 10^{- 3}$ Å$^{2}$ on average above 23 GPa, against $(0.5$--$0.8) \times 10^{- 3}$ Å$^{2}$ at 0 GPa (Fig. S5). Under pressure load, the first-shell distribution, therefore, develops a tail toward long distances that a Gaussian fit absorbs only in part.

\subsection{Compression and local pressure}\label{sec:compression-and-local-pressure}

The EXAFS lattice parameter of Run2 decreases from 3.2911(51) Å at 0 GPa to 3.0650(29) Å at 50.7 GPa ($V/V_{0} = 0.808$) [Fig. 4(a)]; recomputing FEFF at each lattice parameter changes $a$ by at most 0.003 Å. With Eq.~(\ref{eq:8}), the EXAFS volumes give the pressure inside the foil [Fig. 4(b,c)]. Between 15.0 and 50.7 GPa (gold scale), $P_{local} - P_{Au}$ grows linearly from $- 0.1$ to $+ 4.2$ GPa with a slope of 0.106(14). In other words, the foil is about 10\% above the gold marker at the highest pressure. The Nb X-ray diffraction pressures exceed $P_{local}$ by a further 0.7--3.1 GPa. This is expected if diffraction from a few lattice planes is biased by deviatoric stress~\cite{Singh1998}, whereas EXAFS averages over all eight first-neighbor directions. The first pressure point (13.6 GPa) lies 3.5 GPa below gold, probably because the cell had not yet equilibrated. In Run1, the foil follows ruby up to 20 GPa but reaches only 25.1 and 28.3 GPa at nominal 28.5 and 38.7 GPa, which points to a strong gradient or to bridging of the foil in the 150 μm culet. Conversely, forcing the literature EOS through the gold pressures would require $a_{0} = 3.2848(11)$ Å, 0.006 Å below the measured value. The 118 scans at the last point give $a = 3.0642(18)$ Å with a drift of $- 0.0015(5)$ Å per 100 scans ($\approx 0.5$ GPa), which stops after a change of sample position (Sec.~S6).

\begin{figure*}
\centering
\includegraphics[width=0.92\textwidth]{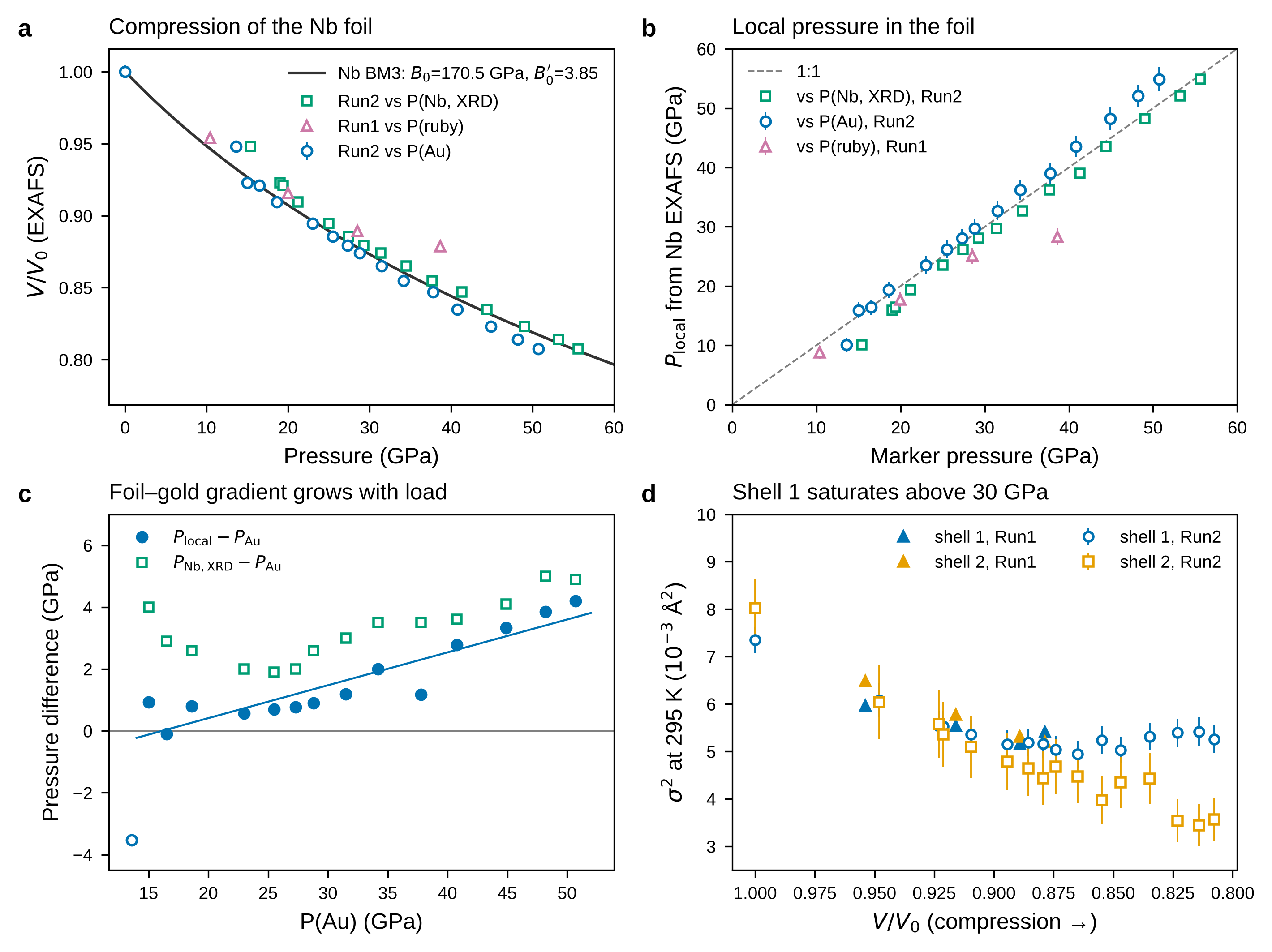}
\caption{\emph{Compression and local pressure.} (a) EXAFS volumes of the Nb foil against gold (Run2), Nb X-ray diffraction (Run2) and ruby (Run1) pressures, with the literature BM3 EOS ($B_{0} = 170.5$ GPa, $B_{0}^{'} = 3.85$). (b) Local pressure from Eq.~(\ref{eq:8}) against the marker pressures. (c) Foil-gold and Nb X-ray diffraction-gold pressure differences; line: linear fit; open circle: first loaded point (13.6 GPa). (d) $\sigma^{2}$ against $V/V_{0}$.}
\label{fig:4}
\end{figure*}

\subsection{Debye--Waller factors and local Grüneisen parameters}\label{sec:debyewaller-factors-and-local-gruxfcneisen-parameters}

Both $\sigma^{2}$ decrease by $\approx 25\%$ by 15 GPa [Fig. 4(d)]. $\sigma_{2}^{2}$ keeps decreasing, to 0.0036 Å$^{2}$ at 50.7 GPa, and the Einstein temperature of the second shell follows a single power law in volume with $\gamma_{2} = 2.11(14)$ [Fig. 5(a)]. $\sigma_{1}^{2}$ follows $\gamma_{1} = 1.53(13)$ up to 30 GPa and then stays at 0.0050--0.0054 Å$^{2}$; above 30 GPa its apparent $\theta_{E}$ even decreases ($\gamma_{1} = - 0.6(2)$). Run1 gives $\gamma_{1} = 1.16(11)$ and $\gamma_{2} = 1.62$ between 10 and 29 GPa. Extrapolating the low-pressure law, $\theta_{E,1}$ would reach $\approx 303$ K at 50.7 GPa and $\sigma_{1}^{2} \approx 0.0040$ Å$^{2}$; the measured value (0.0053 Å$^{2}$), therefore, contains an excess of $\approx 0.0013$ Å$^{2}$ that does not follow the volume.

\begin{figure*}
\centering
\includegraphics[width=0.92\textwidth]{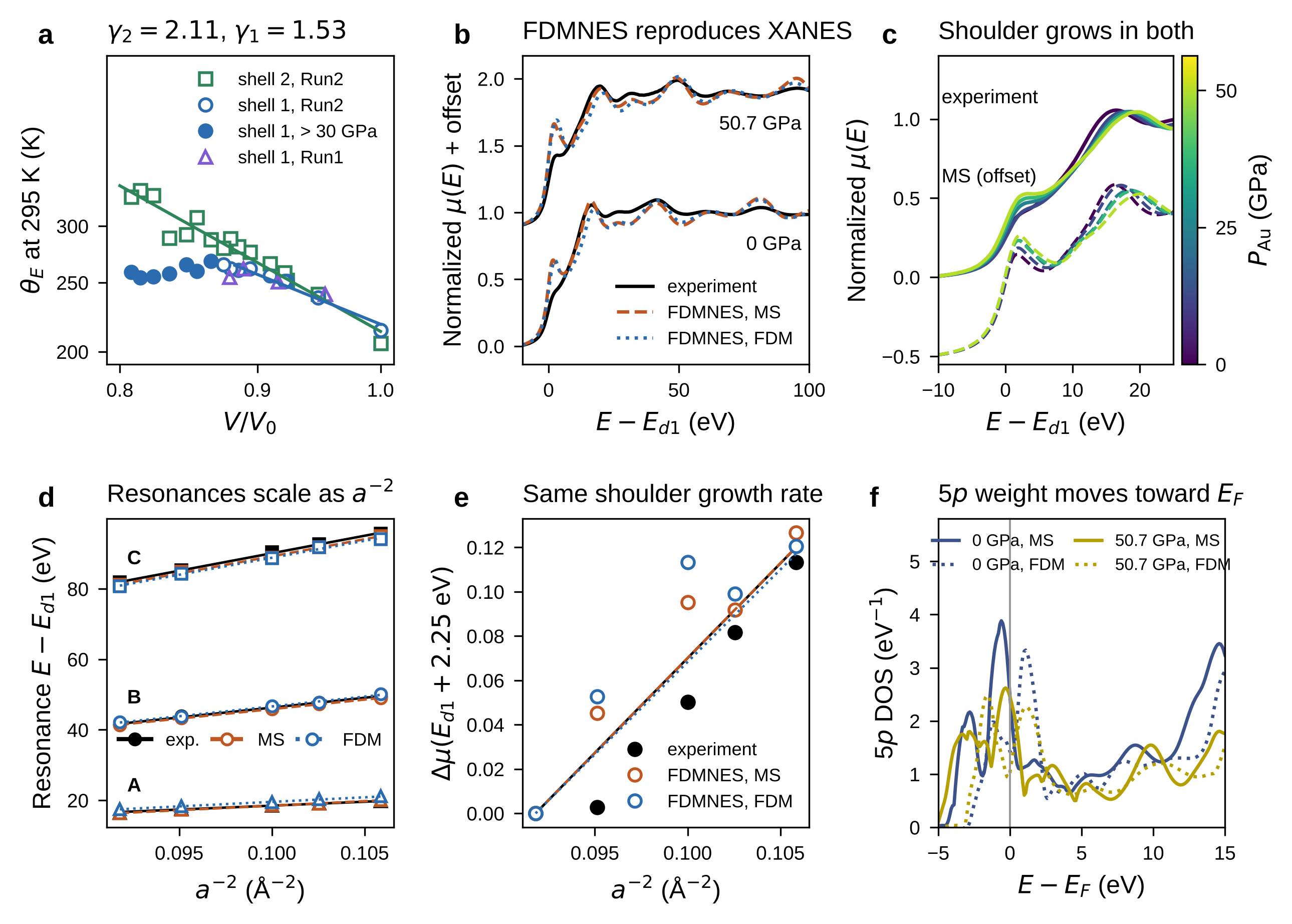}
\caption{\emph{Local Grüneisen parameters and XANES.} (a) Einstein temperatures at 295 K against volume (log--log), with power-law fits giving $\gamma_{2}$ (0--50.7 GPa) and $\gamma_{1}$ (0--30 GPa); filled circles: shell 1 above 30 GPa, not fitted. (b) Measured and FDMNES (MS and FDM) Nb $K$-edge XANES at 0 and 50.7 GPa, referred to the first inflection point $E_{d1}$. (c) Near-edge region between 0 and 50.7 GPa, experiment and MS calculation (offset). (d) Positions of the resonances A, B, and C against $a^{- 2}$; lines: linear fits. (e) Change of the shoulder intensity at $E_{d1} + 2.25$ eV from its 0 GPa value. (f) 5\emph{p}-projected density of states of the absorbing Nb atom at 0 and 50.7 GPa.}
\label{fig:5}
\end{figure*}

\subsection{XANES}\label{sec:xanes}

In the measured Run2 spectra, the first inflection point stays at 18987.75 eV between 15.0 and 50.7 GPa (0.5 eV higher at 13.6 GPa), while the low-energy shoulder (normalized absorption at 18990 eV) grows from 0.420 at 13.6 GPa to 0.543 at 50.7 GPa, linearly in $V/V_{0}$. Over all sixteen Run2 points, the post-edge resonances B and C move to higher energy as $a^{- 2}$ (correlation coefficient 0.997; slopes 537 and 1008 eV Å$^{2}$).

The FDMNES calculations reproduce these trends quantitatively [Fig. 5(b--f)]. All ten calculations converged in the self-consistent cycle, and compression lowers the Fermi level by 1.1 eV (MS) and 1.4 eV (FDM) between 0 and 50.7 GPa (Fig. S8). With measured and calculated spectra referred to their own first inflection point and normalized in the same way, the misfit $\sum\left( \mu_{\exp} - \mu_{calc} \right)^{2}/\sum\mu_{\exp}^{2}$ over $E_{d1} - 10$ to $E_{d1} + 100$ eV is 0.4--0.6\% at every pressure; the MS calculation is slightly closer above 30 GPa (0.42\% against 0.60\% at 37.8 GPa). The calculated resonances A, B, and C lie within about 1.5 eV of the measured ones at every pressure and move linearly with $a^{- 2}$ [Fig. 5(d)]; at the five calculated pressures, the slopes are 222, 559 and 994 eV Å$^{2}$ for the experiment, 257, 541 and 970 eV Å$^{2}$ for MS, and 258, 558, and 965 eV Å$^{2}$ for FDM. The resonances are, therefore, geometric multiple-scattering features that scale with the lattice, as assumed above.

The shoulder grows at the same rate in experiment and calculation [Fig. 5(e)]: 8.5 (experiment), 8.6 (MS) and 8.3 (FDM) in normalized absorption per Å$^{- 2}$ of $a^{- 2}$. The absolute shoulder intensity is overestimated by both calculations (0.64 against 0.40 at 0 GPa), where the measurement exhibits only a weak shoulder; the default convolution is probably too narrow, which affects the height but not the trend. The projected density of states identifies the origin of the growth [Fig. 5(f)]: compression moves Nb 5\emph{p} weight toward the Fermi level. The fraction of the 0--15 eV \emph{p}-projected states that lies within 3 eV of $E_{F}$ increases from 15 to 20\% (MS) and from 28 to 31\% (FDM), and the centroid of these states moves down by 1.0 and 0.5 eV. Because the dipole \emph{K} edge probes exactly these states, the shoulder intensity is an electronic signature of compression that FDMNES captures without adjustable parameters beyond the EXAFS lattice parameter.

\section{Discussion}\label{sec:discussion}

\subsection{Temperature series}\label{sec:temperature-series}

The cryostat series establishes three points. First, both shells follow the correlated Debye model with a common $\theta_{D} \approx 295$ K and negligible static disorder. Second, the first-neighbor bond is measurably anharmonic: $k_{3}/k_{0} = 0.29(14)$ Å$^{- 1}$ reproduces both the growth of $C_{3}$ and the thermal shift of $R_{1}$. Third, the MC inversion confirms the sign and size of $C_{3}$ without the cumulant expansion. Gaussian fits miss the thermal expansion entirely, which is a general warning for EXAFS of metals with overlapping shells. As noted by Frenkel and Rehr~\cite{Frenkel1993}, the asymmetry and the expansion must be fitted together.

\subsection{Thermal versus pressure-induced asymmetry}\label{sec:thermal-versus-pressure-induced-asymmetry}

In the cryostat series, $C_{3}$ grows as $\sigma^{4}$, as expected for thermal motion in a single anharmonic potential, and the MC inversion follows the cumulant fit. Under pressure, the quasi-harmonic picture predicts the opposite of what we observe. Compression stiffens the bond and lowers $\sigma_{1}^{2}$, which should roughly halve the thermal asymmetry between 0 and 50 GPa. Instead, the first-shell asymmetry and width grow above $\approx 20$ GPa, while the second shell keeps stiffening normally ($\gamma_{2} = 2.1$). A non-thermal, positively skewed contribution to the first-shell distribution is, then, required. Its size is consistent with the excess $\sigma_{1}^{2} \approx 0.0013$ Å$^{2}$ inferred from the Grüneisen extrapolation and with the excess MC width. For a static component of that variance ($\approx 0.036$ Å standard deviation), an excess $C_{3}$ of (1.4--2.2)$\times 10^{- 4}$ Å$^{3}$ implies a skewness of 3--5: a one-sided tail, in which a minority of $\langle 111\rangle$ pairs is stretched, rather than a uniform broadening of all bonds. Neither uniform compression nor isotropic thermal motion produces such a tail. It is, however, the natural signature of a distribution of local strains in a polycrystalline foil under a non-hydrostatic load. The XANES does not depict a corresponding anomaly: the resonances follow the average lattice, and the shoulder follows the volume over the whole range, as expected if the excess first-shell disorder involves only a minority of bonds. These conclusions are limited by $k \leq 11$ Å$^{- 1}$ in the DAC and by the shell-1/shell-2 overlap; the sign of the change is robust to the second-shell assumption, but its size is not.

\subsection{Nb among the bcc metals}\label{sec:nb-among-the-bcc-metals}

The behavior of Nb can be placed among the group-V and group-VI metals at three levels.

\emph{Equal stiffness of the two shells.} The common $\theta_{D}$ of the $\langle 111\rangle$ and $\langle 100\rangle$ pairs at ambient pressure is the expected result for a bcc lattice, whose second neighbors contribute substantially to the elastic response. This is what makes a common-lattice two-shell model, with independent $\sigma^{2}$, the natural description for all bcc metals.

\emph{Shell-dependent response to compression.} Under compression the two shells separate: $\gamma_{2} = 2.1$ applies over the whole range, while $\gamma_{1}$ is smaller and changes sign above 30 GPa. The trigonal shear $C_{44}$ couples most directly to displacements along $\langle 111\rangle$, the direction of the first-neighbor bonds. A softening of $C_{44}$, predicted for Nb near 50 GPa~\cite{Landa2006} and responsible for the bcc instability of V at 69 GPa~\cite{Ding2007,Koci2008}, would, therefore, raise $\sigma_{1}^{2}$ relative to $\sigma_{2}^{2}$, as observed. The same pressure range brackets the $T_{c}$ anomaly of Nb at 60--70 GPa~\cite{Struzhkin1997}. Deviatoric stress in solid Ne produces the same signature, because a uniaxial component splits the eight $\langle 111\rangle$ distances more than the six $\langle 100\rangle$ distances; it also explains the higher Nb X-ray diffraction pressures. The two explanations can be told apart: static disorder from deviatoric stress does not depend on temperature, whereas a soft mode stiffens on cooling. A low-temperature DAC series to 70 GPa would, therefore, settle the question. By the same reasoning, we predict that Ta, whose $T_{c}$ is flat to 45 GPa~\cite{Struzhkin1997}, and the group-VI metals Mo and W, whose elastic constants vary smoothly with pressure~\cite{Koci2008}, should possess $\gamma_{1} \approx \gamma_{2}$ in the same pressure range. V should exhibit a stronger first-shell softening well before 69 GPa.

\subsection{X-ray absorption as local pressure gauge}\label{sec:x-ray-absorption-as-local-pressure-gauge}

Four ingredients make the workflow transferable to V, Ta, Cr, Mo, and W. (i) The overlapping $\langle 111\rangle/\langle 100\rangle$ doublet must be fitted with a common lattice parameter, and the second shell must be subtracted before any ratio or MC analysis of the first shell. (ii) A 0 GPa spectrum of the same foil, in the same cell and session, is needed as volume reference: an error of 0.005 Å in $a_{0}$ shifts the derived pressure by $\approx 1$ GPa at 15 GPa and $\approx 2$ GPa at 50 GPa. (iii) The second-shell $\sigma^{2}$ carries the cleaner Grüneisen information, while the first-shell $\sigma^{2}$ and $C_{3}$ are the most sensitive gauges of static disorder and shear softening. (iv) XANES calculations at the EXAFS lattice parameters provide an independent check of the compression through the $a^{- 2}$ scaling of the resonances and separate it from the electronic changes near the edge. With a well-established EOS, the sample, therefore, becomes its own pressure gauge, averaged over the probed volume and over all directions. In Run2, this gauge reads up to 4 GPa above gold at 50 GPa.

\section{Conclusions}\label{sec:conclusions}

Nb $K$-edge X-ray absorption of a single foil, analyzed with one consistent model, gives: $\theta_{D} = 295$ K for the first two shells; a cubic anharmonicity $k_{3}/k_{0} = 0.29(14)$ Å$^{- 1}$ that reproduces the thermal expansion; first-shell asymmetry confirmed by a model-free MC inversion; local Grüneisen parameters $\gamma_{2} = 2.1$ and $\gamma_{1} = 1.5$ (below 30 GPa); and the pressure inside the foil to 50 GPa, up to 4 GPa above the gold marker. FDMNES calculations at the EXAFS lattice parameters reproduce the XANES between 0 and 50.7 GPa, confirm the geometric $a^{- 2}$ scaling of the resonances, and attribute the growth of the edge shoulder to Nb 5\emph{p} states moving toward the Fermi level, as induced under pressure. Above $\approx 30$ GPa, the first shell develops excess, non-thermal disorder and asymmetry. This is consistent either with deviatoric stress or with the $C_{44}$ softening predicted for group-V metals, and low-temperature high-pressure data can separate the two. The workflow (common-lattice two-shell fits, FEFF recomputed at each pressure, outer-shell-subtracted cumulant ratios, MC inversion of $P(r)$, a same-session 0 GPa reference and XANES calculations at the EXAFS lattice parameters) applies directly to the other elemental bcc metals.

\begin{acknowledgments}
The authors acknowledge the European Synchrotron Radiation Facility (ESRF) for provision of beam-time at BM23 (proposals MA5258, HC5890 and IHHC3791) and thank the BM23 staff for their assistance. We also thank Jeroen Jacobs (ESRF High-Pressure Laboratory) for his help with the DAC preparation.
\end{acknowledgments}

\section*{Data availability}

All raw data, codes, and simulated spectra are available from the corresponding author upon reasonable request.


\begin{thebibliography}{99}
\bibitem{Ding2007} Y. Ding, R. Ahuja, J. Shu, P. Chow, W. Luo, and H.-K. Mao, Structural phase transition of vanadium at 69 GPa, Phys. Rev.~Lett. \textbf{98}, 085502 (2007).
\bibitem{Koci2008} L. Koči, Y. Ma, A.~R. Oganov, P. Souvatzis, and R. Ahuja, Elasticity of the superconducting metals V, Nb, Ta, Mo, and W at high pressure, Phys. Rev.~B \textbf{77}, 214101 (2008).
\bibitem{Landa2006} A. Landa, J. Klepeis, P. Söderlind, I. Naumov, O. Velikokhatnyi, L. Vitos, and A. Ruban, Fermi surface nesting and pre-martensitic softening in V and Nb at high pressures, J. Phys. Condens. Matter \textbf{18}, 5079--5085 (2006).
\bibitem{Struzhkin1997} V.~V. Struzhkin, Y.~A. Timofeev, R.~J. Hemley, and H.-K. Mao, Superconducting \emph{T}\textsubscript{c} and electron--phonon coupling in Nb to 132 GPa: magnetic susceptibility at megabar pressures, Phys. Rev.~Lett. \textbf{79}, 4262--4265 (1997).
\bibitem{Zou2018} Y. Zou, Y. Li, H. Chen, D. Welch, Y. Zhao, and B. Li, Thermoelasticity and anomalies in the pressure dependence of phonon velocities in niobium, Appl. Phys. Lett. \textbf{112}, 011901 (2018).
\bibitem{Errandonea2020} D. Errandonea, L. Burakovsky, D.~L. Preston, S.~G. MacLeod, D. Santamaría-Perez, S. Chen, H. Cynn, S.~I. Simak, M.~I. McMahon, J.~E. Proctor, and M. Mezouar, Experimental and theoretical confirmation of an orthorhombic phase transition in niobium at high pressure and temperature, Commun. Mater. \textbf{1}, 60 (2020).
\bibitem{McQueen1970} R.~G. McQueen, S.~P. Marsh, J.~W. Taylor, J.~N. Fritz, and W.~J. Carter, in \emph{High Velocity Impact Phenomena}, edited by R. Kinslow, p.~293. New York: Academic Press (1970).
\bibitem{Katahara1976} K.~W. Katahara, M.~H. Manghnani, and E.~S. Fisher, Pressure derivatives of the elastic moduli of niobium and tantalum, J. Appl. Phys. \textbf{47}, 434--439 (1976).
\bibitem{Takemura2006} K. Takemura and A.~K. Singh, High-pressure equation of state for Nb with a helium-pressure medium: powder x-ray diffraction experiments, Phys. Rev.~B \textbf{73}, 224119 (2006).
\bibitem{Fornasini2015} P. Fornasini and R. Grisenti, On EXAFS Debye--Waller factor and recent advances, J. Synchrotron Rad. \textbf{22}, 1242--1257 (2015).
\bibitem{Frenkel1993} A.~I. Frenkel and J.~J. Rehr, Thermal expansion and x-ray-absorption fine-structure cumulants, Phys. Rev.~B \textbf{48}, 585--588 (1993).
\bibitem{Newville2013} M. Newville, Larch: an analysis package for XAFS and related spectroscopies, J. Phys. Conf. Ser. \textbf{430}, 012007 (2013).
\bibitem{Rehr2000} J.~J. Rehr and R.~C. Albers, Theoretical approaches to x-ray absorption fine structure, Rev.~Mod. Phys. \textbf{72}, 621--654 (2000).
\bibitem{Ankudinov1998} A.~L. Ankudinov, B. Ravel, J.~J. Rehr, and S.~D. Conradson, Real-space multiple-scattering calculation and interpretation of x-ray-absorption near-edge structure, Phys. Rev.~B \textbf{58}, 7565--7576 (1998).
\bibitem{Bunker1983} G. Bunker, Application of the ratio method of EXAFS analysis to disordered systems, Nucl. Instrum. Methods Phys. Res. \textbf{207}, 437--444 (1983).
\bibitem{McGreevy1988} R.~L. McGreevy and L. Pusztai, Reverse Monte Carlo simulation: a new technique for the determination of disordered structures, Mol. Simul. \textbf{1}, 359--367 (1988).
\bibitem{Timoshenko2012} J. Timoshenko, A. Kuzmin, and J. Purans, Reverse Monte Carlo modeling of thermal disorder in crystalline materials from EXAFS spectra, Comput. Phys. Commun. \textbf{183}, 1237--1245 (2012).
\bibitem{Sevillano1979} E. Sevillano, H. Meuth, and J.~J. Rehr, Extended x-ray absorption fine structure Debye--Waller factors. I. Monatomic crystals, Phys. Rev.~B \textbf{20}, 4908--4911 (1979).
\bibitem{Joly2001} Y. Joly, X-ray absorption near-edge structure calculations beyond the muffin-tin approximation, Phys. Rev.~B \textbf{63}, 125120 (2001).
\bibitem{Bunau2009} O. Bunău and Y. Joly, Self-consistent aspects of x-ray absorption calculations, J. Phys. Condens. Matter \textbf{21}, 345501 (2009).
\bibitem{SM} See Supplemental Material at [URL will be inserted by publisher] for the data maps, fit tables, phase differences, Monte Carlo validation, pressure-series tables, volume-reference tests and FDMNES details.
\bibitem{Singh1998} A.~K. Singh, C. Balasingh, H.-K. Mao, R.~J. Hemley, and J. Shu, Analysis of lattice strains measured under nonhydrostatic pressure, J. Appl. Phys. \textbf{83}, 7567--7575 (1998).
\end{thebibliography}
\end{document}